\documentclass[aps,prl,twocolumn,superscriptaddress,nofootinbib,longbibliography]{revtex4-1}

\usepackage{amsmath,amssymb,amsthm,bm,graphicx,xcolor,mathrsfs,ulem}
\usepackage[caption=false]{subfig}
\usepackage[colorlinks=true,linkcolor=blue,citecolor=blue,urlcolor=blue]{hyperref}
\newcommand{\red}[1]{\textcolor{red}{#1}}
\newcommand{\blue}[1]{\textcolor{blue}{#1}}
\newcommand{\orange}[1]{\textcolor{orange}{#1}}

\begin{document}

\title{Scalar-Induced Gravitational Waves in Full General Relativity}

\author{Zhuan Ning}
\email{ningzhuan17@mails.ucas.ac.cn}
\affiliation{School of Fundamental Physics and Mathematical Sciences, Hangzhou Institute for Advanced Study, UCAS, Hangzhou 310024, China}
\affiliation{Institute of Theoretical Physics, Chinese Academy of Sciences, Beijing 100190, China}
\affiliation{University of Chinese Academy of Sciences, Beijing 100049, China}

\author{Xiang-Xi Zeng}
\email{zengxiangxi@sjtu.edu.cn}
\affiliation{State Key Laboratory of Dark Matter Physics, Tsung-Dao Lee Institute and School of Physics and Astronomy, Shanghai Jiao Tong University, Shanghai 201210, China}
\affiliation{Key Laboratory for Particle Astrophysics and Cosmology (MOE), and Shanghai Key Laboratory for Particle Physics and Cosmology, Shanghai Jiao Tong University, Shanghai 201210, China}

\author{Rong-Gen Cai}
\email{caironggen@nbu.edu.cn}
\affiliation{Institute of Fundamental Physics and Quantum Technology, \& School of Physical Science and Technology, Ningbo University, Ningbo 315211, China}

\author{Shao-Jiang Wang}
\email{schwang@itp.ac.cn}
\affiliation{Institute of Theoretical Physics, Chinese Academy of Sciences, Beijing 100190, China}
\affiliation{Asia Pacific Center for Theoretical Physics (APCTP), Pohang 37673, Korea}

\begin{abstract}
    Scalar-induced gravitational waves (SIGWs) arise from nonlinear interactions of primordial curvature perturbations, calling for a fully nonperturbative treatment at large amplitudes. For the first time, we use numerical-relativity simulations to calculate their spectra in full general relativity. For Gaussian curvature perturbations with a narrow lognormal power spectrum peaked at $k_\star$ and with integrated amplitude $A_\zeta$, the extracted spectra recover the standard second-order prediction at small amplitudes. At intermediate amplitudes ($A_\zeta \sim 10^{-3}$), the results reveal a multipeaked structure with higher acoustic resonances near $k_n/k_\star \simeq n/\sqrt{3}$. This structure is potentially accessible to space-based interferometers and may provide a distinctive fingerprint of enhanced, narrowly peaked curvature perturbations. At larger amplitudes ($A_\zeta \sim 10^{-2}$), the integrated spectral power decreases by about $20\%$ relative to second order, while the dominant peak is unexpectedly suppressed by about $50\%$, which can bias the inferred primordial black-hole (PBH) abundance by several orders of magnitude. These findings underscore the necessity of full general relativity for modeling SIGWs from large curvature perturbations and inferring the abundance of associated PBHs.
\end{abstract}

\maketitle

\textit{Introduction---}
Primordial fluctuations seed cosmic microwave background (CMB) anisotropies and large-scale structure in the Universe~\cite{Planck:2018vyg}. These fluctuations could be enhanced on smaller scales, potentially producing primordial black holes (PBHs) and sizeable scalar-induced gravitational waves (SIGWs). See, e.g., Refs.~\cite{Sasaki:2018dmp,Carr:2020gox,Yuan:2021qgz,Domenech:2021ztg} for reviews. PBHs and SIGWs provide complementary probes of primordial perturbations on otherwise inaccessible scales~\cite{Bugaev:2010bb,Allahverdi:2020bys,Kimura:2021sqz,Wang:2022nml,Assadullahi:2009jc,Inomata:2018epa,Romero-Rodriguez:2021aws,NANOGrav:2023hvm,KAGRA:2025swt}. Recent evidence for a stochastic gravitational-wave (GW) background reported by pulsar timing array (PTA) collaborations (NANOGrav, EPTA, PPTA, and CPTA)~\cite{NANOGrav:2023gor,EPTA:2023fyk,Reardon:2023gzh,Xu:2023wog} has further stimulated studies of SIGWs as a potential source of the signal~\cite{Vaskonen:2020lbd,DeLuca:2020agl,Kohri:2020qqd,Domenech:2020ers,Inomata:2020xad,Bhattacharya:2020lhc}.

For Gaussian primordial fluctuations, SIGW interpretations of the PTA signal typically invoke a primordial spectral amplitude $A_\zeta \sim 10^{-2}$--$10^{-1}$~\cite{NANOGrav:2023hvm,Wang:2023sij,Zhao:2026jax,Du:2026oim}. Producing an appreciable PBH abundance likewise typically requires $A_\zeta \sim 10^{-2}$~\cite{Domenech:2021ztg}. The standard calculation of SIGWs treats the scalar perturbations linearly and computes their tensor response at second order~\cite{Ananda:2006af,Baumann:2007zm,Kohri:2018awv,Espinosa:2018eve}. For such large primordial fluctuations, however, higher-order corrections may become important, raising questions about the validity of the standard second-order treatment. Existing studies have computed third-order tensor perturbations, finding an enhancement of the GW amplitude and additional high-frequency power~\cite{Yuan:2019udt,Zhou:2021vcw,Chang:2022nzu,Chang:2023vjk}. Recent analyses further highlight the importance of third-order contributions for the integrated GW energy density and the interpretation of the PTA signal~\cite{Wang:2023sij,Zhao:2026jax}.

However, these studies do not include all relevant higher-order source terms and cross-correlations. In more general settings, higher-order corrections need not be positive. Negative contributions can arise, for example, from correlations between third-order induced tensors and primordial tensors~\cite{Chen:2022dah,Picard:2025bwq}, or from cross-correlations involving primordial non-Gaussianity~\cite{Chang:2023aba}. For purely Gaussian scalar initial conditions, however, the sign of the complete higher-order correction remains an open question~\cite{Zhou:2021vcw,Chang:2023vjk}.

Calculations beyond third order are challenging, as the number of terms grows rapidly with perturbative order. Although recent diagrammatic methods offer a systematic way to organize higher-order perturbations~\cite{Zhou:2024ncc}, evaluating the high-dimensional momentum integrals remains computationally demanding.

In this Letter, we address these limitations using numerical relativity to evolve the coupled Einstein--radiation system directly, without a perturbative truncation.\footnote{Recent studies use lattice simulations to compute SIGWs with primordial non-Gaussianity, while retaining linear scalar evolution and a quadratic tensor source~\cite{Zeng:2025cer,Zeng:2025tno,Caravano:2026hca}. Related studies have also explored other nonlinear aspects of cosmological GW production~\cite{DeLuca:2019llr,Ning:2025ogq,Zeng:2025law,Ning:2025yvj,Jedamzik:2010hq,Fernandez:2023ddy,Domenech:2026svk}.} As a starting point, we focus on Gaussian curvature perturbations with a narrow lognormal power spectrum. Our simulations recover the second-order result in the weak-amplitude limit and reveal a multipeaked spectrum with higher acoustic resonances at intermediate amplitudes. At larger amplitudes, both the dominant peak and the integrated spectral power are suppressed despite the enhanced high-frequency contribution. We also discuss the observational implications for space-based interferometers and PBH abundance inference.

\textit{Fully GR setup---}
We evolve the Einstein equations coupled to a perfect fluid with $p = \rho/3$, using $G = c = 1$. The Gaussian initial curvature perturbation has the dimensionless lognormal power spectrum~\cite{Pi:2020otn}
\begin{equation}
    \mathcal{P}_\zeta(k) = \frac{A_\zeta}{\sqrt{2\pi}\,\sigma_\zeta}\exp\!\left[-\frac{\ln^2(k/k_\star)}{2\sigma_\zeta^2}\right],
\end{equation}
where $A_\zeta = \int\mathcal{P}_\zeta(k)\,\mathrm{d}\ln k$. We fix $\sigma_\zeta = 0.05$ as a representative narrow primordial spectrum and vary $A_\zeta$ from the weakly to the strongly perturbed regime. Growing-mode long-wavelength initial data are constructed from $\zeta(\boldsymbol{x})$~\cite{Shibata:1999zs,Harada:2015yda}, with the fluid variables obtained from the constraint equations~\cite{Yoo:2024lhp,Ning:2026jkk}. Initially, we set the reference scale factor to $a_{\mathrm{ref}} = 1$ and choose the Hubble parameter such that $H_0/k_\star = 5$.

Our implementation uses \textsc{GRChombo}~\cite{Clough:2015sqa,Radia:2021smk,Andrade:2021rbd}, with BSSN geometry evolution and flux-conservative radiation hydrodynamics~\cite{Ning:2026jkk,Ning:2026long}. We use fourth-order spatial derivatives and Runge--Kutta time integration, together with WENO-Z5 primitive reconstruction and an HLLE fluid flux. The production grid has $512^3$ cells in a periodic cube of side $L$, with $k_\star L = 40\pi$. For gauge conditions, we use a vanishing shift and choose a cosmological $1+\log$ lapse condition to recover conformal time in the homogeneous limit~\cite{Ning:2026jkk},
\begin{equation}
    \partial_\tau\alpha = \mathcal{H}_{\mathrm{ref}}\alpha - 4a_{\mathrm{ref}}\alpha(K - K_{\mathrm{ref}}),
\end{equation}
where $\alpha$ is the lapse, $K$ is the trace of the extrinsic curvature, and $K_{\mathrm{ref}} = -3H_{\mathrm{ref}}$. The reference radiation-dominated background satisfies $H_{\mathrm{ref}} = 1/(H_0\tau^2)$ and $\mathcal{H}_{\mathrm{ref}} = 1/\tau$. This choice is motivated by Ref.~\cite{Kou:2021bij}, which found large artificial GW enhancements from gauge modes in geodesic slicing, while suitably chosen $1+\log$ slicing reduced their contribution.

We extract the GW spectrum from the time derivative of the dimensionless spatial metric perturbation~\cite{Kou:2021bij}. The proper volume $V = \int\sqrt{\gamma}\,\mathrm{d}^3x$ defines a global scale factor $a_V = (V/L^3)^{1/3}$~\cite{Buchert:1999er,Bentivegna:2015flc} and the average $\langle X\rangle_V = V^{-1}\int X\sqrt{\gamma}\,\mathrm{d}^3x$. We define
\begin{equation}
    \begin{aligned}
        q_{ij} &\equiv \frac{\gamma_{ij}}{a_V^2} - \delta_{ij}, \qquad \mathcal{D}_{ij} \equiv \frac{\partial_\tau q_{ij}}{\langle\alpha\rangle_V}, \\
        H_V &\equiv \frac{1}{a_V\langle\alpha\rangle_V}\frac{\mathrm{d}a_V}{\mathrm{d}\tau} = -\frac{\langle\alpha K\rangle_V}{3\langle\alpha\rangle_V}.
    \end{aligned}
\end{equation}
Here, $\gamma_{ij}$ is the spatial metric and $\gamma$ its determinant. We use $\mathrm{d}t_V = \langle\alpha\rangle_V\mathrm{d}\tau$ to convert coordinate-time derivatives. The time variable $t_V$ agrees with cosmic time in the homogeneous limit. After a Fourier transverse-traceless (TT) projection, we compute the GW spectrum
\begin{equation}
    \Omega_{\mathrm{GW}}^{\mathrm{GR}}(k) = \frac{k^3}{24\pi^2 L^3 H_V^2}\int\frac{\mathrm{d}\Omega_k}{4\pi}\sum_{i,j}\left|\widehat{\mathcal{D}}_{ij}^{\mathrm{TT}}(\boldsymbol{k})\right|^2,
\end{equation}
where $\widehat{\mathcal{D}}_{ij} = \int\mathcal{D}_{ij}e^{-i\boldsymbol{k}\cdot\boldsymbol{x}}\,\mathrm{d}^3x$. We compare GW spectra near $k_\star\tau = 40\pi$. Although the extraction is not uniquely defined in a general inhomogeneous spacetime~\cite{Kou:2021bij,Aurrekoetxea:2024ypv}, we test the robustness of the principal spectral features against alternative extraction prescriptions and slicing conditions in the accompanying study~\cite{Ning:2026long}.

To isolate nonlinear effects, we also evolve the second-order perturbation equations on an FLRW background, matching the initial curvature realization, numerical grid, final time, and spectral analysis. Numerical details and resolution tests up to $1024^3$ cells are provided in the Supplemental Material.

\begin{figure}[htbp]
    \centering
    \includegraphics[width=\linewidth]{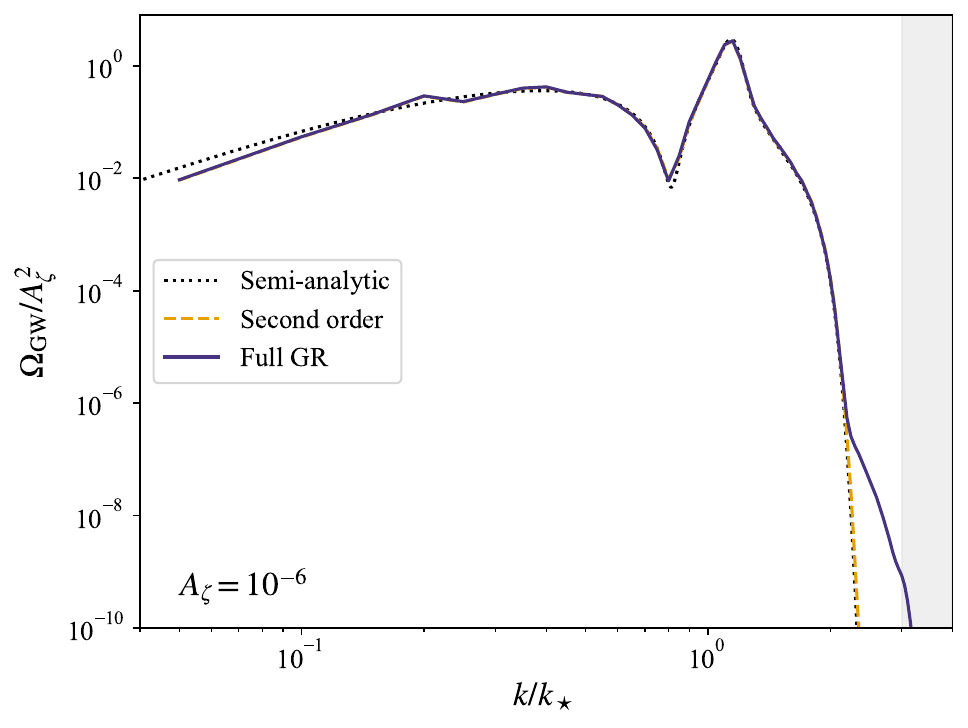}
    \caption{Perturbative-limit comparison at $A_\zeta = 10^{-6}$. The solid, dashed, and dotted curves show full GR, the numerical second-order result, and the semianalytic prediction, respectively. Spectra are divided by $A_\zeta^2$. The shaded region, $k/k_\star > 3$, is excluded from the main quantitative analysis throughout this Letter.}
    \label{fig:perturbative-limit}
\end{figure}

\textit{Agreement in the perturbative limit---}
We first establish the weak-amplitude reference for the nonlinear comparisons. Fig.~\ref{fig:perturbative-limit} compares the full-GR spectrum at $A_\zeta = 10^{-6}$ with the realization-matched numerical second-order spectrum and the semianalytic prediction. The semianalytic reference is computed with \textsc{SIGWfast}~\cite{Witkowski:2022mtg}.

Dividing by $A_\zeta^2$ removes the leading second-order amplitude scaling. Full GR reproduces the infrared structure, the dominant resonance, and the rapid high-frequency decline. In the infrared, the slight deviation from the semianalytic ensemble prediction is consistent with realization fluctuations in sparsely populated low-$k$ shells. The full-GR spectrum is nevertheless nearly indistinguishable from the realization-matched numerical second-order spectrum over the dominant part of the signal. At higher frequencies, however, the full-GR spectrum exhibits excess power relative to the second-order reference. This excess becomes more pronounced at larger amplitudes, as discussed below.

\begin{figure}[htbp]
    \centering
    \includegraphics[width=\linewidth]{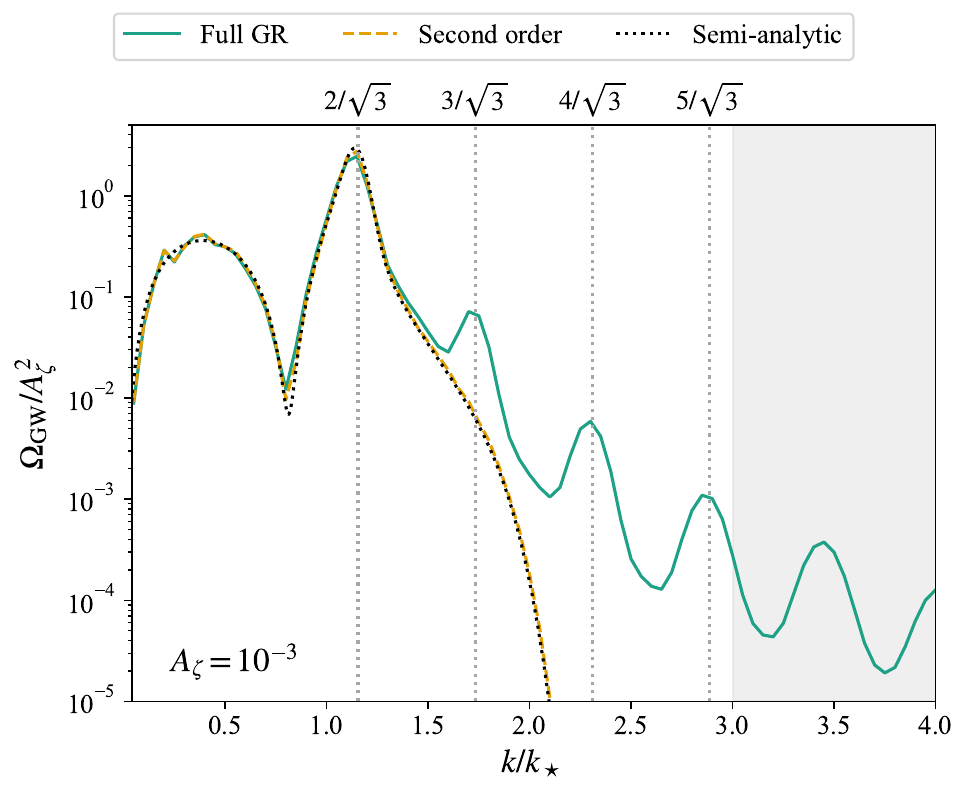}
    \caption{Multipeaked GW spectrum at $A_\zeta = 10^{-3}$. The full-GR spectrum is compared with the numerical and semianalytic second-order spectra. Wave number is plotted linearly. Vertical guides mark the acoustic resonance locations $k/k_\star = n/\sqrt{3}$ for $n = 2,\ldots,5$.}
    \label{fig:acoustic-resonances}
\end{figure}

\textit{Emergence of a multipeaked spectrum---}
At $A_\zeta = 10^{-3}$, the full-GR spectrum develops a sequence of additional peaks beyond the dominant second-order resonance, as shown in Fig.~\ref{fig:acoustic-resonances}. These peaks are absent from the numerical second-order reference despite the same initial realization.

The peak locations admit a simple acoustic interpretation. For a radiation fluid, the sound speed is $c_s = 1/\sqrt{3}$, so scalar oscillations concentrated near $k_\star$ have characteristic frequency $c_s k_\star$. Their nonlinear products can generate higher sum-frequency channels~\cite{Cai:2019amo,Zeng:2024ovg}. Matching such a channel to the tensor frequency suggests the approximate resonance condition
\begin{equation}
    \frac{k_n}{k_\star} \simeq n c_s = \frac{n}{\sqrt{3}}.
\end{equation}

The $n = 2$ channel corresponds to the dominant second-order resonance, while the additional maxima lie close to the $n = 3$, $4$, and $5$ guides. Their alignment supports the interpretation of the peak sequence as higher acoustic resonances. A secondary resonance near $k/k_\star \simeq 3/\sqrt{3}$ was also reported in calculations including third-order corrections~\cite{Yuan:2019udt,Zhou:2021vcw,Chang:2022nzu,Wang:2023sij,Zhao:2026jax}. Full-GR evolution thus reveals a hierarchy of higher acoustic resonances extending the pattern anticipated by third-order perturbation theory. Gaussian curvature perturbations with a single-peaked primordial power spectrum can generate a multipeaked GW spectrum through nonlinear evolution. Such a spectrum is therefore not a unique signature of multiple primordial scales~\cite{Cai:2019amo,Zeng:2024ovg} or primordial non-Gaussianity~\cite{Cai:2018dig}.

\begin{figure}[htbp]
    \centering
    \includegraphics[width=\linewidth]{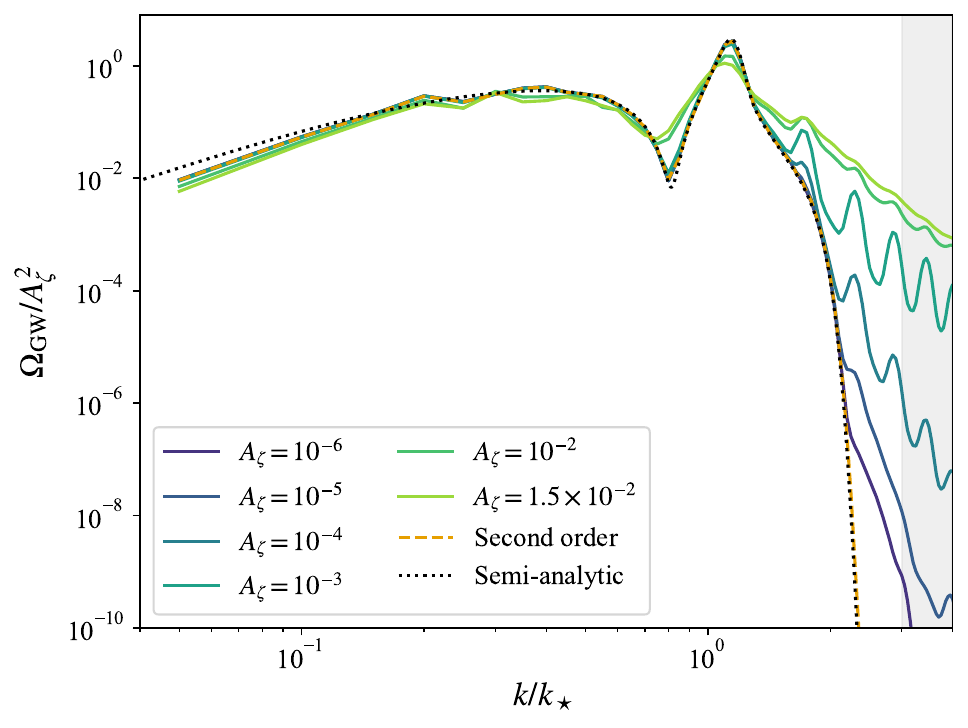}
    \caption{Amplitude-dependent spectral reshaping. Colored solid curves show six full-GR spectra. The dashed and dotted curves show the numerical and semianalytic second-order references.}
    \label{fig:spectral-reshaping}
\end{figure}

\textit{Suppression of peak and integrated power---}
Fig.~\ref{fig:spectral-reshaping} shows the normalized spectra across $10^{-6} \leq A_\zeta \leq 1.5\times10^{-2}$. As the primordial amplitude increases, the excess over the second-order prediction extends toward lower frequencies, and the higher resonances eventually become less distinct. Remarkably, the dominant resonance is progressively suppressed.

\begin{figure}[htbp]
    \centering
    \includegraphics[width=\linewidth]{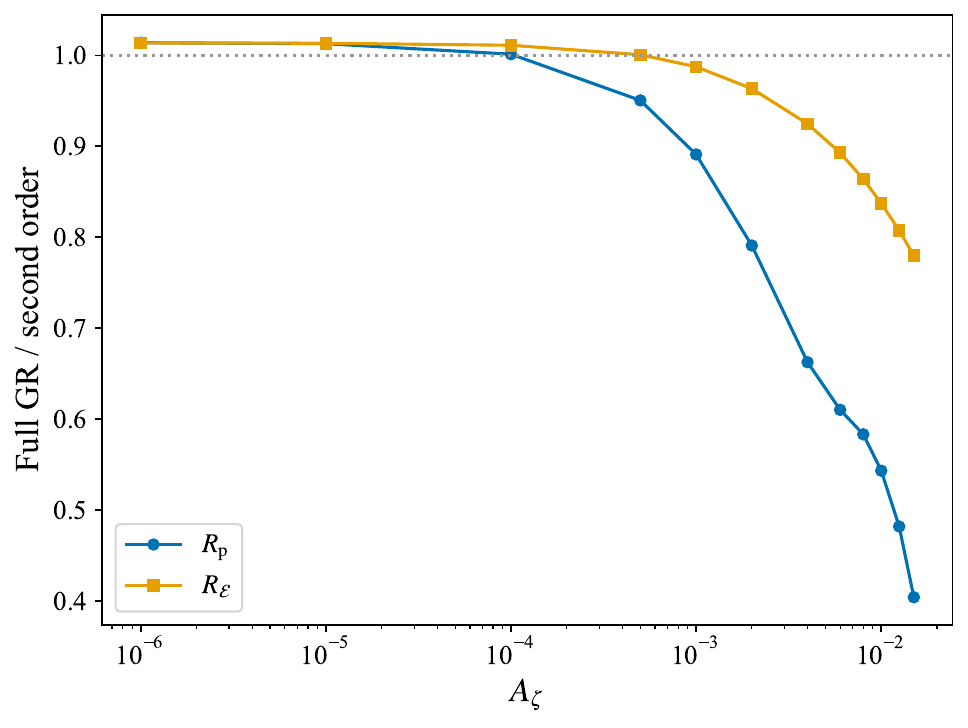}
    \caption{Suppression relative to the realization-matched numerical second-order spectrum. Circles show the peak-height ratio $R_{\mathrm{p}}$, Eq.~\eqref{eq:peak-ratio}. Squares show the integrated-power ratio $R_{\mathcal{E}}$, Eq.~\eqref{eq:integrated-ratio}. Points denote simulated amplitudes and the dotted horizontal line indicates unity.}
    \label{fig:suppression}
\end{figure}

To quantify the suppression of the dominant peak, we define
\begin{equation}
    R_{\mathrm{p}}(A_\zeta) = \frac{\displaystyle\max_k\Omega_{\mathrm{GW}}^{\mathrm{GR}}(k,A_\zeta)}{\displaystyle\max_k\Omega_{\mathrm{GW}}^{(2)}(k,A_\zeta)},
    \label{eq:peak-ratio}
\end{equation}
where each maximum is taken separately over the spectral bins with $k/k_\star < 3$. Fig.~\ref{fig:suppression} shows that $R_{\mathrm{p}}$ decreases systematically from approximately unity in the weak-amplitude limit to $0.54$ at $A_\zeta = 10^{-2}$ and $0.40$ at $1.5\times10^{-2}$, corresponding to peak suppressions of about $46\%$ and $60\%$, respectively.

To determine whether the enhanced high-frequency power compensates for the loss around the dominant resonance, we define the cumulative spectral power
\begin{equation}
    \mathcal{E}_X(K,A_\zeta) = \int_{k_{\min}}^K \Omega_{\mathrm{GW}}^X(k,A_\zeta)\,\mathrm{d}\ln k,
\end{equation}
where $X = \mathrm{GR}$ or $(2)$ and $k_{\min} = 0.05k_\star$ is the first nonzero spectral bin. The integrated-power ratio in Fig.~\ref{fig:suppression} is
\begin{equation}
    R_{\mathcal{E}}(A_\zeta) = \frac{\mathcal{E}_{\mathrm{GR}}(3k_\star,A_\zeta)}{\mathcal{E}_{(2)}(3k_\star,A_\zeta)}.
    \label{eq:integrated-ratio}
\end{equation}
The integrated-power ratio falls more slowly than the peak-height ratio, reaching approximately $0.84$ at $A_\zeta = 10^{-2}$ and $0.78$ at $1.5\times10^{-2}$. Changing the upper integration limit from $3k_\star$ to $2.5k_\star$ or $4k_\star$ changes these ratios only at the sub-percent level. Further checks are presented in the Supplemental Material.

Therefore, the additional high-frequency power does not fully compensate for the deficit around the dominant resonance. The full-GR spectrum cannot be reproduced by adding an everywhere nonnegative higher-order contribution to the second-order prediction.

\begin{figure}[htbp]
    \centering
    \includegraphics[width=\linewidth]{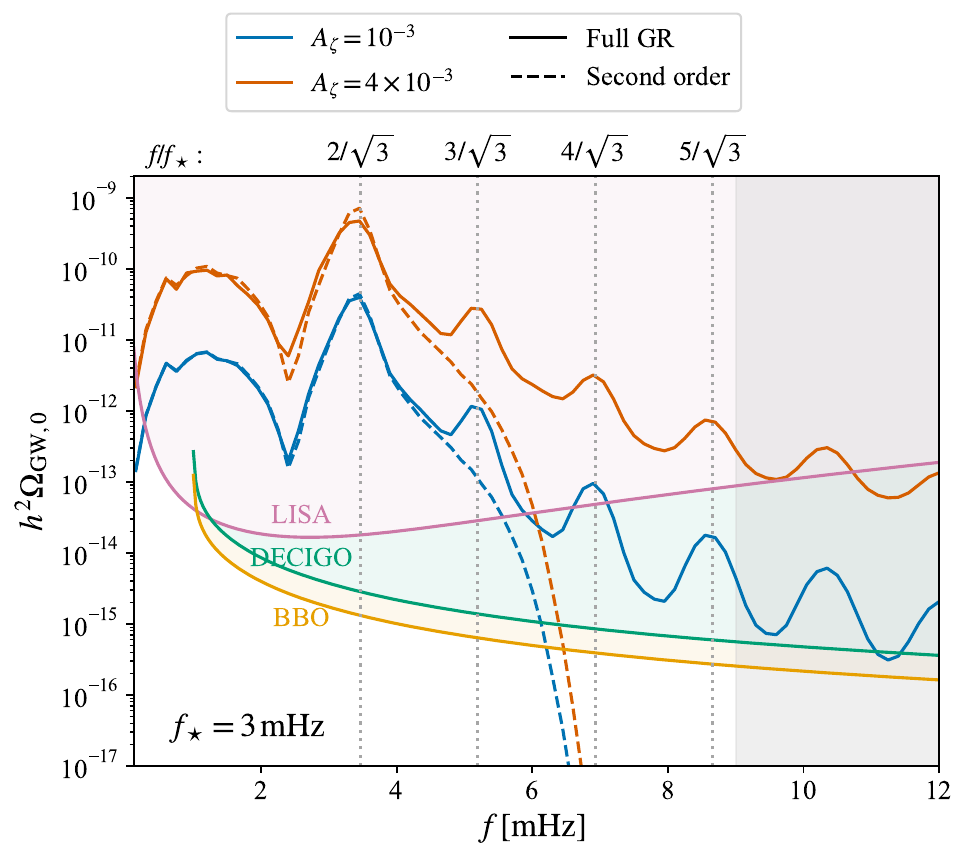}
    \caption{Present-day GW spectra for $f_\star = 3\,\mathrm{mHz}$ at $A_\zeta = 10^{-3}$ and $4\times10^{-3}$. Solid and dashed spectra show full GR and numerical second order. Frequency is plotted linearly to highlight the nearly equally spaced resonances, with guides at $f/f_\star = n/\sqrt{3}$ for $n = 2,\ldots,5$. Colored detector curves show LISA, DECIGO, and BBO sensitivities~\cite{Schmitz:2020syl}. Gray shading denotes $f > 3f_\star$.}
    \label{fig:gw-observatories}
\end{figure}

\textit{Observational implications---}
We redshift the radiation-era spectra to today assuming a standard adiabatic thermal history~\cite{Domenech:2021ztg},
\begin{equation}
    h^2\Omega_{\mathrm{GW},0}(f) \simeq 1.62\times10^{-5}\Omega_{\mathrm{GW}}(k),
\end{equation}
where $h$ is the reduced Hubble constant today and $f = f_\star k/k_\star$. We choose $f_\star = 3\,\mathrm{mHz}$, corresponding to asteroid-mass PBHs with $M_{\mathrm{PBH}} \sim 10^{22}\,\mathrm{g}$, and compare with the sensitivity curves of LISA, DECIGO, and BBO~\cite{Thrane:2013oya,Schmitz:2020syl} in Fig.~\ref{fig:gw-observatories}.

For $A_\zeta \sim 10^{-3}$, some higher resonances lie above the sensitivity curves in the frequency range where the second-order spectrum rapidly decreases. Their approximately equal spacing may provide a distinctive spectral fingerprint of enhanced, narrowly peaked primordial curvature perturbations.

The suppressed dominant peak also changes the PBH abundance inferred from a SIGW signal~\cite{Saito:2008jc,Saito:2009jt,Chen:2019xse,Dandoy:2023jot,Iovino:2024tyg,An:2026dfj}. We estimate $f_{\mathrm{PBH}} \equiv \Omega_{\mathrm{PBH},0}/\Omega_{\mathrm{DM},0}$ using threshold statistics of the nonlinear compaction function, including critical collapse~\cite{Ferrante:2022mui,Cecchini:2025oks}. We adopt a representative narrow-spectrum threshold $\mathcal{C}_{\mathrm{th}} = 0.59$~\cite{Musco:2020jjb} and $M_{\mathrm{PBH}}/M_H = 3.3(\mathcal{C} - \mathcal{C}_{\mathrm{th}})^{0.36}$~\cite{Ferrante:2022mui}, where $M_H$ is the horizon mass. See the Supplemental Material for details.

\begin{figure}[htbp]
    \centering
    \includegraphics[width=\linewidth]{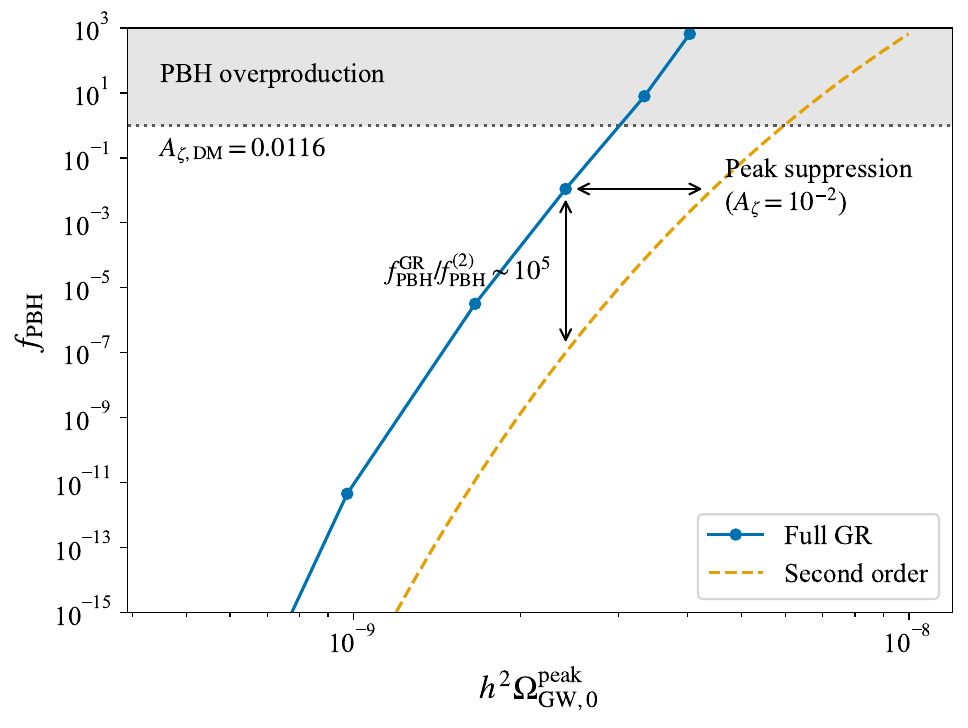}
    \caption{PBH abundance versus present-day SIGW peak height at $f_\star = 3\,\mathrm{mHz}$. The same collapse prescription is paired with full-GR peaks (solid line) or second-order peaks (dashed line). The arrows show peak suppression at fixed $A_\zeta = 10^{-2}$ and the resulting abundance bias at fixed GW peak. $A_{\zeta,\mathrm{DM}}$ gives $f_{\mathrm{PBH}} = 1$. The shaded region denotes PBH overproduction.}
    \label{fig:pbh-inference}
\end{figure}

Suppose a future observation detects a SIGW spectrum with a present-day peak height $h^2\Omega_{\mathrm{GW},0}^{\mathrm{peak}}$. For a given primordial spectral shape and scale, Fig.~\ref{fig:pbh-inference} shows how the inferred PBH abundance depends on the GW prediction when we adopt the same collapse model. For a signal generated at $A_\zeta = 10^{-2}$ in full GR, matching its peak height with the second-order prediction gives $A_\zeta^{(2)} \simeq 7.37\times10^{-3}$. The corresponding inferred PBH abundance decreases from $\sim 10^{-2}$ to $\sim 10^{-7}$, a difference of about five orders of magnitude. Thus, a moderate change in the GW peak can produce an exponentially amplified bias in PBH inference.

\textit{Discussion---}
Tensor perturbations beyond linear order are gauge-dependent~\cite{Matarrese:1997ay,Hwang:2017oxa,Tomikawa:2019tvi,Inomata:2019yww,Domenech:2020xin,Ali:2020sfw,DeLuca:2019ufz,Yuan:2019fwv,Lu:2020diy,Yuan:2025seu,Domenech:2025ccu}. Our accompanying study~\cite{Ning:2026long} shows that direct TT projection of the conformal trace-free extrinsic curvature reproduces the principal spectral changes, which also persist under moderate variations of the lapse condition within the zero-shift gauge family. Numerical instabilities currently limit our exploration of larger primordial amplitudes. Overcoming these instabilities, understanding the origin of the suppression, and exploring other primordial spectral shapes and non-Gaussian initial conditions are left for future work.

Overall, our results demonstrate that fully nonlinear evolution can both generate additional resonant features and suppress the dominant SIGW signal, with important consequences for reconstructing primordial fluctuations from GW observations.

\textit{Acknowledgments---}
This work is supported by the National Key Research and Development Program of China Grants (No. 2021YFC2203004 and No. 2021YFA0718304) and the National Natural Science Foundation of China Grants (No. 12422502, No. 12547110, No. 12588101, No. 12235019, and No. 12447101). X.-X. Z. acknowledges support from the Special Fund for Theoretical Physics of the National Natural Science Foundation of China (NSFC) under Grant No.12647134.

\bibliography{ref}

\def\includedinmain{}
\ifdefined\includedinmain
\else
    \documentclass[aps,prl,twocolumn,superscriptaddress,nofootinbib,longbibliography]{revtex4-1}

    \usepackage{amsmath,amssymb,amsthm,bm,graphicx,xcolor,mathrsfs}
    \usepackage[caption=false]{subfig}
    \usepackage[colorlinks=true,linkcolor=blue,citecolor=blue,urlcolor=blue]{hyperref}
    \newcommand{\red}[1]{\textcolor{red}{#1}}
    \newcommand{\blue}[1]{\textcolor{blue}{#1}}
    \newcommand{\orange}[1]{\textcolor{orange}{#1}}

    \begin{document}
\fi

\clearpage
\onecolumngrid

\begin{center}
    \textbf{\large Supplemental Material for} \\[2pt]
    \textbf{\large ``Scalar-Induced Gravitational Waves in Full General Relativity''}
\end{center}

\twocolumngrid

\setcounter{secnumdepth}{4}

\setcounter{section}{0}
\setcounter{equation}{0}
\setcounter{figure}{0}
\setcounter{table}{0}

\renewcommand{\thesection}{\Roman{section}}
\renewcommand{\theequation}{S\arabic{equation}}
\renewcommand{\thefigure}{S\arabic{figure}}
\renewcommand{\thetable}{S\arabic{table}}

\renewcommand{\theHsection}{S\Roman{section}}
\renewcommand{\theHequation}{S\arabic{equation}}
\renewcommand{\theHfigure}{S\arabic{figure}}
\renewcommand{\theHtable}{S\arabic{table}}

\section{Numerical framework}

We provide the numerical details and supporting tests for the spectra presented in the Letter. We use geometric units $G = c = 1$ and metric signature $(-,+,+,+)$. Numerical coordinate time is denoted by $\tau$. For the baseline gauge, it agrees with conformal time in the homogeneous limit. A more extensive discussion of the numerical framework, extraction prescriptions, and gauge comparisons is given in our accompanying study~\cite{Ning:2026long}.

The spacetime metric is written in the standard $3+1$ form,
\begin{equation}
    \mathrm{d}s^2 = -\alpha^2 \mathrm{d}\tau^2 + \gamma_{ij} \left(\mathrm{d}x^i + \beta^i \mathrm{d}\tau\right) \left(\mathrm{d}x^j + \beta^j \mathrm{d}\tau\right),
\end{equation}
where $\alpha$, $\beta^i$, and $\gamma_{ij}$ are the lapse, shift, and spatial metric. With $n_\mu = (-\alpha,0,0,0)$ the future-directed unit normal to a constant-$\tau$ slice, our extrinsic-curvature convention is
\begin{equation}
    K_{ij} = -\frac{1}{2\alpha} \left(\partial_\tau \gamma_{ij} - \mathcal{L}_\beta \gamma_{ij}\right).
\end{equation}
We evolve the Einstein equations with the matter-coupled BSSN formulation in \textsc{GRChombo}~\cite{Clough:2015sqa,Radia:2021smk,Andrade:2021rbd}. The conformal variables are
\begin{equation}
    \begin{aligned}
        \chi &\equiv \gamma^{-1/3}, \qquad \tilde{\gamma}_{ij} \equiv \chi \gamma_{ij}, \\
        K &\equiv \gamma^{ij}K_{ij}, \qquad \tilde{A}_{ij} \equiv \chi\left(K_{ij} - \frac{1}{3}\gamma_{ij}K\right), \\
        \tilde{\Gamma}^{i} &\equiv \tilde{\gamma}^{jk}\tilde{\Gamma}^{i}{}_{jk},
    \end{aligned}
\end{equation}
where $\gamma \equiv \det(\gamma_{ij})$.

The radiation fluid has stress-energy tensor
\begin{equation}
    T^{\mu\nu} = (\rho + p)u^\mu u^\nu + p g^{\mu\nu}, \qquad p = \omega\rho,
\end{equation}
with $\omega = 1/3$ and proper energy density $\rho$. Decomposing $u^\mu = W(n^\mu + v^\mu)$, where $n_\mu v^\mu = 0$, gives $W = (1 - \gamma_{ij}v^iv^j)^{-1/2}$. The Eulerian projections are
\begin{equation}
    \begin{aligned}
        E &= (\rho + p)W^2 - p, \\
        S_i &= (\rho + p)W^2 v_i, \\
        S_{ij} &= (\rho + p)W^2 v_i v_j + p \gamma_{ij}.
    \end{aligned}
\end{equation}
The Hamiltonian and momentum constraints are
\begin{equation}
    \begin{aligned}
        \mathscr{H} &\equiv {}^{(3)}R + K^2 - K_{ij}K^{ij} - 16\pi E = 0, \\
        \mathscr{M}_i &\equiv D_jK^j{}_i - D_iK - 8\pi S_i = 0,
    \end{aligned}
    \label{eq:supp-constraints}
\end{equation}
where ${}^{(3)}R$ and $D_i$ are the spatial Ricci scalar and covariant derivative.

We evolve the densitized conserved variables $\boldsymbol{\mathcal{U}} = (\mathcal{E},\mathcal{S}_i)$, where $\mathcal{E} = \sqrt{\gamma}E$ and $\mathcal{S}_i = \sqrt{\gamma}S_i$, in flux-conservative form~\cite{Yoo:2024lhp,Ning:2026jkk},
\begin{equation}
    \partial_\tau\boldsymbol{\mathcal{U}} + \partial_j\boldsymbol{\mathcal{F}}^j = \boldsymbol{\mathcal{Q}},
\end{equation}
with flux components
\begin{equation}
    \begin{aligned}
        \mathcal{F}_{E}^{j} &= \mathcal{E}(\alpha v^j - \beta^j) + \alpha\sqrt{\gamma}\,p v^j, \\
        \mathcal{F}_{S_i}^{j} &= \mathcal{S}_i(\alpha v^j - \beta^j) + \alpha\sqrt{\gamma}\,p\delta_i{}^j,
    \end{aligned}
\end{equation}
and geometric sources
\begin{equation}
    \begin{aligned}
        \mathcal{Q}_{E} &= \alpha\sqrt{\gamma}\,S^{ij}K_{ij} - \sqrt{\gamma}\,S^i\partial_i\alpha, \\
        \mathcal{Q}_{S_i} &= -\mathcal{E}\,\partial_i\alpha + \mathcal{S}_j\partial_i\beta^j + \frac{1}{2}\alpha\sqrt{\gamma}\,S^{jk}\partial_i\gamma_{jk}.
    \end{aligned}
\end{equation}

The conversion from conserved to primitive variables is analytic. Writing $S^2 = \gamma^{ij}S_iS_j$ gives
\begin{equation}
    \omega\rho^2 + (1 - \omega)E\rho - (E^2 - S^2) = 0.
\end{equation}
For radiation fluid, the physical solution reduces to
\begin{equation}
    \rho = \sqrt{4E^2 - 3S^2} - E, \qquad v^i = \frac{\gamma^{ij}S_j}{E + p}.
\end{equation}
We recover these variables at every Runge--Kutta stage rather than evolve them independently.

The fluid fluxes use component-wise WENO-Z5 reconstruction of $(\rho,v^i)$. For each left-biased stencil, its three candidate polynomials have ideal weights $d_r = (1/10,6/10,3/10)$ and nonlinear weights
\begin{equation}
    \begin{aligned}
        \widehat{w}_r &= d_r\left[1 + \left(\frac{\tau_5}{\beta_r + \epsilon_{\mathrm{W}}}\right)^{p_{\mathrm{W}}}\right], \\
        w_r &= \frac{\widehat{w}_r}{\sum_{s = 0}^{2}\widehat{w}_s}, \qquad \tau_5 = |\beta_0 - \beta_2|.
    \end{aligned}
\end{equation}
Here $\beta_r$ are the Jiang--Shu smoothness indicators. The right state follows by reflecting the stencil. We use $p_{\mathrm{W}} = 2$ and fixed $\epsilon_{\mathrm{W}} = 10^{-12}$ for every primitive component. Geometric variables are interpolated to the interface with a fourth-order midpoint stencil. The reconstructed primitives and common interface geometry determine the left and right conserved states and physical fluxes.

We combine the states with the HLLE flux,
\begin{equation}
    \widehat{\boldsymbol{\mathcal{F}}} = \frac{s_+\boldsymbol{\mathcal{F}}_L - s_-\boldsymbol{\mathcal{F}}_R + s_+s_-(\boldsymbol{\mathcal{U}}_R - \boldsymbol{\mathcal{U}}_L)}{s_+ - s_-},
\end{equation}
where $s_- \leq 0$ and $s_+ \geq 0$ bound the relativistic characteristic speeds of both interface states, including the sound speed $c_s = 1/\sqrt{3}$. The fluid update uses the difference of adjacent numerical fluxes divided by the grid spacing. Geometric evolution and fluid-source derivatives use fourth-order finite differences, and the coupled system is integrated with classical fourth-order Runge--Kutta time stepping. We add no Kreiss--Oliger dissipation.

For the initial data, we sample a Gaussian curvature perturbation with the lognormal dimensionless spectrum specified in the Letter. In our Fourier convention,
\begin{equation}
    \begin{aligned}
        \zeta(\boldsymbol{x}) &= \int\frac{\mathrm{d}^3k}{(2\pi)^3}\,\zeta_{\boldsymbol{k}}e^{i\boldsymbol{k}\cdot\boldsymbol{x}}, \\
        \langle\zeta_{\boldsymbol{k}}\zeta_{\boldsymbol{k}'}\rangle_{\mathrm{ens}} &= (2\pi)^3\delta^{(3)}(\boldsymbol{k} + \boldsymbol{k}')P_\zeta(k), \\
        P_\zeta(k) &= \frac{2\pi^2}{k^3}\mathcal{P}_\zeta(k).
    \end{aligned}
\end{equation}
At fixed resolution, the amplitude scan uses the same Gaussian realization, scaled by $\sqrt{A_\zeta}$.

We construct the initial geometry from $\zeta(\boldsymbol{x})$ using the growing-mode long-wavelength solution in constant-mean-curvature slicing and normal threading~\cite{Shibata:1999zs,Harada:2015yda}. The initial fluid variables are then obtained from the Hamiltonian and momentum constraints~\cite{Yoo:2024lhp,Ning:2026jkk}.

For the gauge condition, we use vanishing shift and
\begin{equation}
    \partial_\tau\alpha = \mathcal{H}_{\mathrm{ref}}\alpha - 4a_{\mathrm{ref}}\alpha(K - K_{\mathrm{ref}}),
\end{equation}
where $K_{\mathrm{ref}} = -3H_{\mathrm{ref}}$. The homogeneous limit is $\alpha = a_{\mathrm{ref}}$ and $\tau$ agrees with conformal time. The time step is
\begin{equation}
    \Delta\tau = \min\!\left(C_{\mathrm{CFL}}\Delta x,\frac{C_H}{\mathcal{H}_{\mathrm{ref}}}\right),
\end{equation}
with $C_{\mathrm{CFL}} = 0.25$ and $C_H = 0.01$. The second term resolves the rapid early-time background expansion.

The simulations use a uniform periodic Cartesian grid without adaptive mesh refinement. The production parameters are
\begin{equation}
    \begin{aligned}
        N &= 512, \qquad L = 2\pi, \qquad \Delta x = L/N, \\
        k_\star &= 20, \qquad H_0 = 100, \qquad \sigma_\zeta = 0.05.
    \end{aligned}
\end{equation}
The analytic radiation reference has $a_{\mathrm{ref}} = H_0\tau$, $H_{\mathrm{ref}} = 1/(H_0\tau^2)$, and $\mathcal{H}_{\mathrm{ref}} = 1/\tau$, with initial time $\tau_{\mathrm{ini}} = H_0^{-1}$ and $a_{\mathrm{ref},\mathrm{ini}} = 1$. All production spectra are evaluated near the common final epoch $k_\star\tau_f = 40\pi$.

\section{Second-order reference evolution}

The numerical second-order reference evolves the linear scalar potential $\Phi$ and a quadratically sourced tensor on an analytic radiation background. The retained scalar and tensor sectors in Newtonian gauge have the metric
\begin{equation}
    \begin{aligned}
        \mathrm{d}s^2 &= -a_{\mathrm{ref}}^2(1 + 2\Phi)\,\mathrm{d}\tau^2 \\
        &\quad + a_{\mathrm{ref}}^2\left[(1 - 2\Phi)\delta_{ij} + h_{ij}\right]\mathrm{d}x^i\mathrm{d}x^j.
    \end{aligned}
\end{equation}
Here $\Phi$ is first order and $h_{ij}$ is second order. With a prime denoting $\mathrm{d}/\mathrm{d}\tau$, the evolution equations are
\begin{equation}
    \begin{aligned}
        \Phi'' + 4\mathcal{H}_{\mathrm{ref}}\Phi' - \frac{1}{3}\nabla^2\Phi &= 0, \\
        h_{ij}'' + 2\mathcal{H}_{\mathrm{ref}}h_{ij}' - \nabla^2 h_{ij} &= 2\Sigma_{ij},
    \end{aligned}
\end{equation}
where $\nabla^2$ is the flat-space Laplacian and
\begin{equation}
    \begin{aligned}
        \Sigma_{ij} &= -4\Phi\partial_i\partial_j\Phi - 2\partial_i\Phi\partial_j\Phi \\
        &\quad + \frac{1}{\mathcal{H}_{\mathrm{ref}}^2}\partial_i(\Phi' + \mathcal{H}_{\mathrm{ref}}\Phi)\partial_j(\Phi' + \mathcal{H}_{\mathrm{ref}}\Phi).
    \end{aligned}
\end{equation}
These equations follow the usual second-order SIGW construction~\cite{Ananda:2006af,Baumann:2007zm,Kohri:2018awv,Espinosa:2018eve}.

Initially, we set $\Phi = 2\zeta/3$, $\Phi' = 0$, and $h_{ij} = h_{ij}' = 0$~\cite{Zeng:2025cer}. The sampled curvature perturbation, grid, periodic boundaries, fourth-order derivative operators, time integrator, and reference time-step prescription match the full-GR calculation. We evolve an auxiliary unprojected $h_{ij}$ and apply the TT projection in Fourier space after evolution. The spectrum is computed from $h_{ij}'/a_{\mathrm{ref}}$, the tensor derivative with respect to reference cosmic time. At fixed realization, the second-order spectrum scales as $A_\zeta^2$.

We also compute the semianalytic prediction with \textsc{SIGWfast}~\cite{Witkowski:2022mtg}. The semianalytic spectrum is a late-time wave-averaged ensemble prediction, whereas the numerical second-order calculation retains the discrete realization and final time of the full-GR run. The latter thus provides a matched reference for identifying spectral changes caused by fully nonlinear evolution.

\section{Gravitational-wave extraction}

The metric-perturbation estimator uses the proper-volume scale factor and average introduced in the Letter~\cite{Buchert:1999er,Bentivegna:2015flc},
\begin{equation}
    \begin{aligned}
        a_V &= (V/L^3)^{1/3}, \qquad V = \int\sqrt{\gamma}\,\mathrm{d}^3x, \\
        \langle X\rangle_V &= \frac{1}{V}\int X\sqrt{\gamma}\,\mathrm{d}^3x.
    \end{aligned}
\end{equation}
Periodic boundaries remove the integrated shift divergence, giving
\begin{equation}
    \mathcal{H}_V \equiv \frac{1}{a_V}\frac{\mathrm{d}a_V}{\mathrm{d}\tau} = -\frac{1}{3}\langle\alpha K\rangle_V.
\end{equation}
We introduce the time variable $t_V$ through $\mathrm{d}t_V = \langle\alpha\rangle_V\mathrm{d}\tau$, which agrees with cosmic time in the homogeneous limit. The volume expansion rate with respect to this time is
\begin{equation}
    H_V \equiv \frac{1}{a_V}\frac{\mathrm{d}a_V}{\mathrm{d}t_V} = \frac{\mathcal{H}_V}{\langle\alpha\rangle_V} = -\frac{\langle\alpha K\rangle_V}{3\langle\alpha\rangle_V}.
\end{equation}

Writing $q_{ij} = \gamma_{ij}/a_V^2 - \delta_{ij}$, the ADM kinematic relation gives
\begin{equation}
    \partial_\tau q_{ij} = \frac{1}{a_V^2}\left[-2\alpha K_{ij} + \mathcal{L}_\beta\gamma_{ij} - 2\mathcal{H}_V\gamma_{ij}\right].
\end{equation}
The input to the TT projection is
\begin{equation}
    \mathcal{D}_{ij} = \frac{\partial_\tau q_{ij}}{\langle\alpha\rangle_V}.
\end{equation}
The box Fourier transform is
\begin{equation}
    \widehat{\mathcal{D}}_{ij}(\boldsymbol{k}) = \int_{L^3}\mathcal{D}_{ij}(\boldsymbol{x})e^{-i\boldsymbol{k}\cdot\boldsymbol{x}}\,\mathrm{d}^3x.
\end{equation}
The TT projector is
\begin{equation}
    \begin{aligned}
        \widehat{\mathcal{D}}_{ij}^{\mathrm{TT}} &= \Lambda_{ij,lm}\widehat{\mathcal{D}}_{lm}, \\
        \Lambda_{ij,lm} &= P_{il}P_{jm} - \frac{1}{2}P_{ij}P_{lm}, \\
        P_{ij} &= \delta_{ij} - \frac{k_{L,i}k_{L,j}}{k_L^2},
    \end{aligned}
\end{equation}
with the fourth-order centered-derivative symbol
\begin{equation}
    k_{L,i} = \frac{8\sin(k_i\Delta x) - \sin(2k_i\Delta x)}{6\Delta x}.
\end{equation}
Thus transversality uses the same first-derivative operator as the evolution. Tensor traces and contractions in the projection use $\delta_{ij}$.

Using the coordinate-volume average $\langle Y\rangle_c = L^{-3}\int Y\,\mathrm{d}^3x$, we evaluate
\begin{equation}
    \rho_{\mathrm{GW}}^{\mathrm{GR}} = \frac{1}{32\pi}\left\langle \mathcal{D}_{ij}^{\mathrm{TT}}\mathcal{D}_{ij}^{\mathrm{TT}}\right\rangle_c.
\end{equation}
Normalizing by $\rho_{c,V} = 3H_V^2/(8\pi)$ gives
\begin{equation}
    \begin{aligned}
        \Omega_{\mathrm{GW}}^{\mathrm{GR}}(k) &\equiv \frac{1}{\rho_{c,V}}\frac{\mathrm{d}\rho_{\mathrm{GW}}^{\mathrm{GR}}}{\mathrm{d}\ln k} \\
        &= \frac{k^3}{24\pi^2 L^3 H_V^2}\int\frac{\mathrm{d}\Omega_k}{4\pi}\sum_{i,j}\left|\widehat{\mathcal{D}}_{ij}^{\mathrm{TT}}(\boldsymbol{k})\right|^2.
    \end{aligned}
\end{equation}
Here $\mathrm{d}\Omega_k$ is the solid-angle element at fixed $k$. The numerical second-order spectrum uses the same projection and shell averaging, with $\mathcal{D}_{ij}$ replaced by $h_{ij}'/a_{\mathrm{ref}}$ and $H_V$ by $H_{\mathrm{ref}}$.

\section{Checks of the integrated spectral power}

The cumulative spectral power in the Letter is evaluated separately for full GR and the numerical second-order reference,
\begin{equation}
    \mathcal{E}_X(K,A_\zeta) = \int_{k_{\min}}^K\Omega_{\mathrm{GW}}^X(k,A_\zeta)\,\mathrm{d}\ln k,
\end{equation}
where $k_{\min} = 2\pi/L = 0.05k_\star$ is the first nonzero numerical bin and $X = \mathrm{GR},(2)$.

\begin{figure}[htbp]
    \centering
    \includegraphics[width=\linewidth]{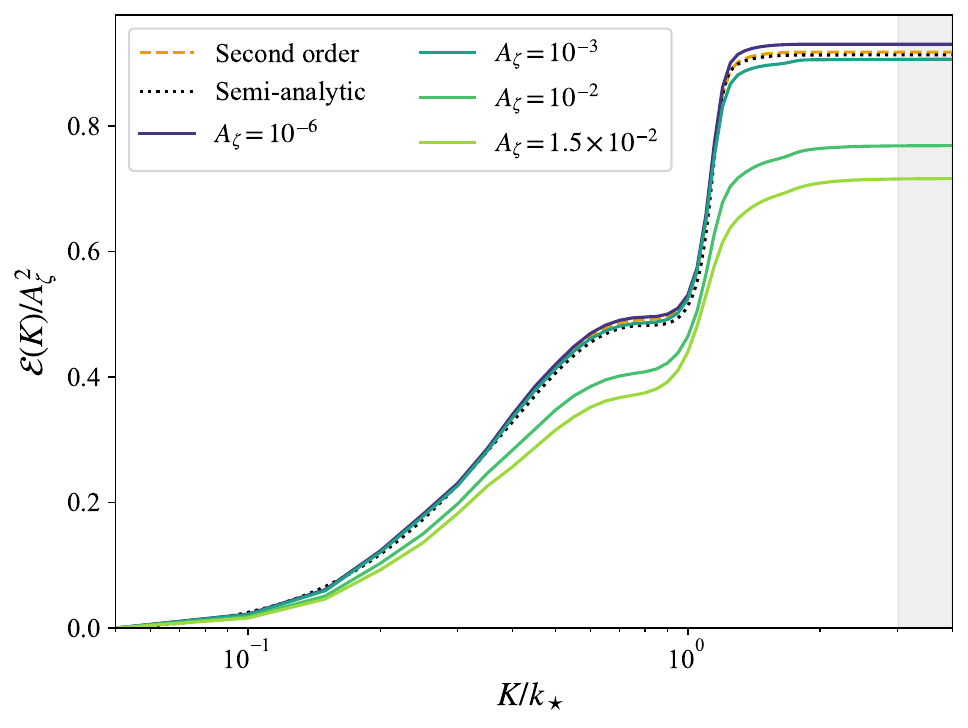}
    \caption{Normalized cumulative spectral power $\mathcal{E}_X(K)/A_\zeta^2$ as a function of the upper wave-number cutoff for representative full-GR amplitudes, the numerical second-order spectrum, and the semianalytic prediction. The common lower limit is $k_{\min} = 0.05k_\star$. The shaded region, $K/k_\star > 3$, illustrates sensitivity to an extended integration range and is not included in the quantitative ratios reported in the Letter.}
    \label{fig:supp-cumulative}
\end{figure}

Figure~\ref{fig:supp-cumulative} shows the cumulative spectral powers divided by $A_\zeta^2$ as functions of the upper cutoff. Most of the accumulated power comes from the infrared shoulder and dominant resonance. At larger amplitudes, the additional high-frequency contribution increases the cumulative power beyond the principal peak, but does not compensate for the deficit relative to second order. The cumulative curves approach a plateau before the far-ultraviolet portion of the displayed spectrum.

At the reporting cutoff $K = 3k_\star$, the ratios are approximately $0.84$ and $0.78$ for $A_\zeta = 10^{-2}$ and $1.5\times10^{-2}$, respectively. Changing the upper limit to $2.5k_\star$ or $4k_\star$ changes the ratios only at the sub-percent level. The integrated suppression is therefore insensitive to the precise ultraviolet cutoff within the tested range.

\section{Resolution and constraint tests}

\begin{figure*}[htbp]
    \centering
    \includegraphics[width=0.95\linewidth]{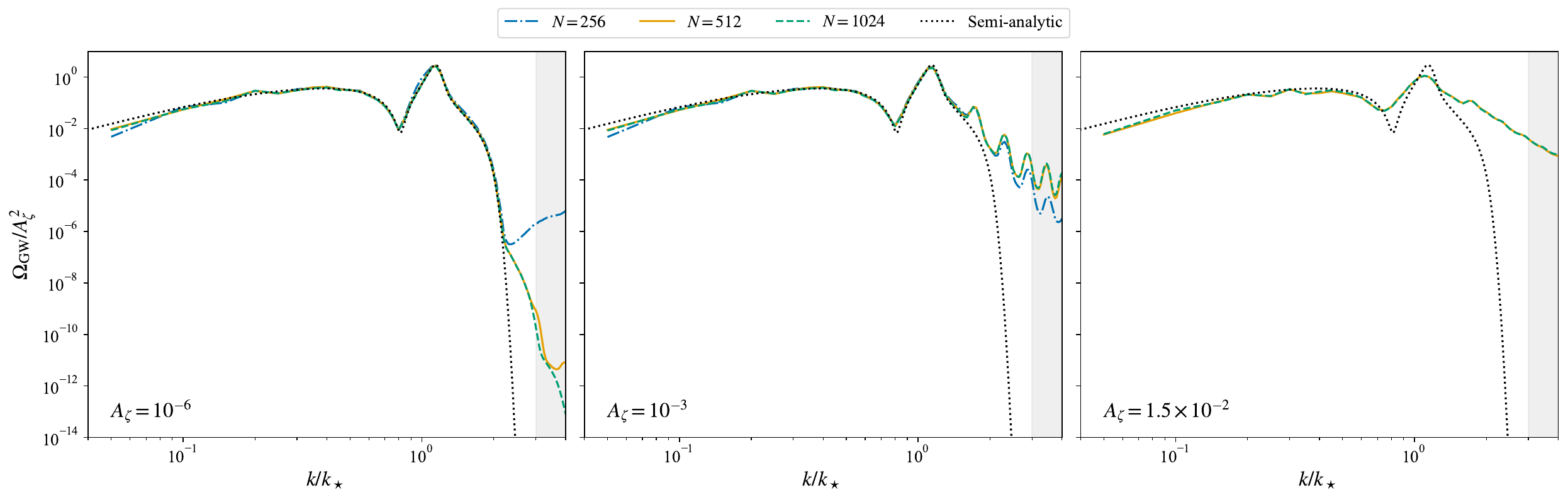}
    \caption{Resolution dependence of the full-GR metric spectra at $A_\zeta = 10^{-6}$, $10^{-3}$, and $1.5\times10^{-2}$, from left to right. Blue dash-dotted, orange solid, and green dashed curves show $N = 256$, $512$, and $1024$, respectively. The strongest case includes only the two finer grids. Spectra are divided by $A_\zeta^2$. The black dotted curve is the semianalytic prediction. The shaded region is excluded from main quantitative analysis.}
    \label{fig:supp-resolution-spectra}
\end{figure*}

We compare $N = 256$, $512$, and $1024$ at fixed box size and physical parameters. Figure~\ref{fig:supp-resolution-spectra} shows the metric spectra for $A_\zeta = 10^{-6}$, $10^{-3}$, and $1.5\times10^{-2}$. The two weaker cases have all three resolutions. The strongest case has only $N = 512$ and $1024$, since the coarsest simulation did not reach the final epoch. At each resolution, the full-GR and numerical second-order runs use the same sampled curvature perturbation.

At $A_\zeta = 10^{-6}$, the principal resonance and rapid high-frequency decline are recovered at all resolutions. The peak-height and integrated-power ratios relative to the corresponding numerical second-order result approach unity, with percent-level agreement on the two finer grids. At $A_\zeta = 10^{-3}$, the leading additional maxima persist with similar positions and contrast on the $512^3$ and $1024^3$ grids. Between these two resolutions, the dominant-peak ratios differ by less than a percent, while the integrated-power ratios differ by about a percent. The coarser grid exhibits larger differences in high-frequency amplitude. For $A_\zeta = 1.5\times10^{-2}$, both finer grids retain substantial peak suppression and enhanced high-frequency power. Increasing $N$ from $512$ to $1024$ raises the peak-height and integrated-power ratios by approximately $3$ and $4$ percentage points, respectively. Thus, the nonlinear effects persist with increasing resolution.

We also monitor the residuals of the constraints in Eq.~\eqref{eq:supp-constraints} through their coordinate-volume root-mean-square norms,
\begin{equation}
    \begin{aligned}
        \|\mathscr{H}\|_2 &= \left[\frac{1}{L^3}\int\mathscr{H}^2\,\mathrm{d}^3x\right]^{1/2}, \\
        \|\mathscr{M}\|_2 &= \left[\frac{1}{L^3}\int\delta^{ij}\mathscr{M}_i\mathscr{M}_j\,\mathrm{d}^3x\right]^{1/2}.
    \end{aligned}
\end{equation}

\begin{figure*}[htbp]
    \centering
    \includegraphics[width=0.95\linewidth]{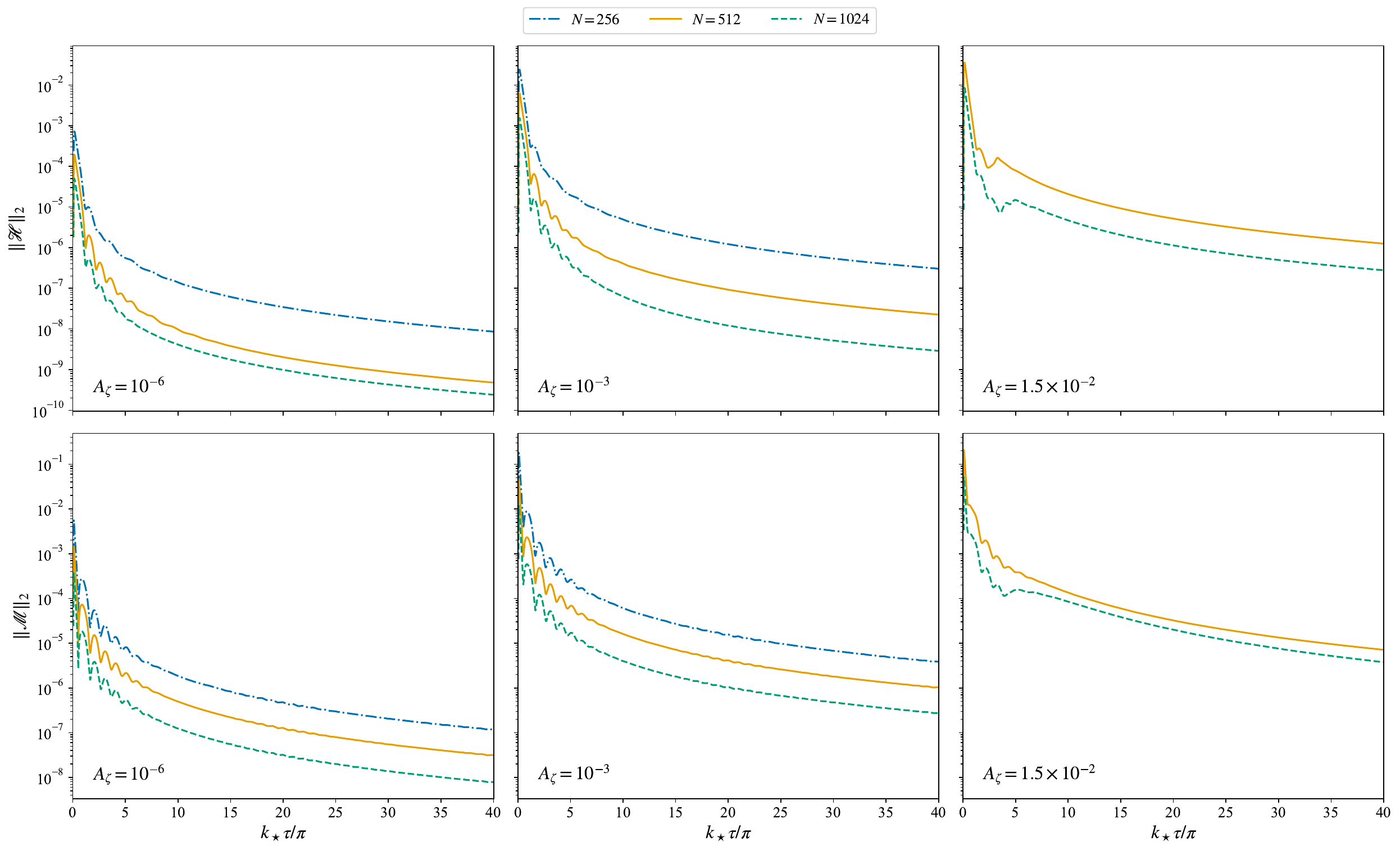}
    \caption{Evolution of the Hamiltonian (top row) and momentum (bottom row) constraint norms for the runs in Fig.~\ref{fig:supp-resolution-spectra}. Columns correspond to $A_\zeta = 10^{-6}$, $10^{-3}$, and $1.5\times10^{-2}$. Line colors and styles follow Fig.~\ref{fig:supp-resolution-spectra}.}
    \label{fig:supp-resolution-constraints}
\end{figure*}

Figure~\ref{fig:supp-resolution-constraints} shows that both residuals decrease with increasing resolution at all three amplitudes. These constraint histories provide a complementary check of the coupled geometry and fluid solver.

Together, these tests support the perturbative-limit agreement, the higher acoustic peaks, and the substantial suppression of the dominant resonance and integrated power. The Letter uses $k/k_\star < 3$ for peak comparisons and $k/k_\star \leq 3$ for the band integral. The deeper ultraviolet is displayed for completeness but is not used for main quantitative statements.

\section{Present-day GW spectra and PBH abundance}

For the observational illustrations, we assume a standard adiabatic thermal history after GW generation during radiation domination. Entropy conservation and $\rho_{\mathrm{GW}} \propto a^{-4}$ give~\cite{Domenech:2021ztg}
\begin{equation}
    h^2\Omega_{\mathrm{GW},0}(f) = h^2\Omega_{r,0}\frac{g_{*,\rho,c}}{g_{*,\rho,0}}\left(\frac{g_{*,s,0}}{g_{*,s,c}}\right)^{4/3}\Omega_{\mathrm{GW},c}(k),
\end{equation}
where the subscript $c$ denotes the radiation-era extraction epoch and $g_{*,\rho}$ and $g_{*,s}$ are the effective energy and entropy degrees of freedom. We take $h^2\Omega_{r,0} = 4.18\times10^{-5}$, $g_{*,\rho,0} = 3.36$, $g_{*,s,0} = 3.91$, and $g_{*,\rho,c} = g_{*,s,c} = 106.75$, yielding the factor $1.62\times10^{-5}$ used in the Letter. Frequencies are assigned by $f = f_\star k/k_\star$, with $f_\star = 3\,\mathrm{mHz}$. The same conversion is applied to the full-GR and numerical second-order spectra.

The PBH estimate follows threshold statistics of the nonlinear compaction function~\cite{Ferrante:2022mui,Cecchini:2025oks}. We define $\mathcal{C} \equiv 2\delta M/R$, where $R$ is the areal radius and $\delta M$ is the enclosed mass excess relative to the background at the same areal radius. In the spherical long-wavelength approximation on comoving slices during radiation domination, $\mathcal{C} = \mathcal{C}_{\mathrm{G}} - 3\mathcal{C}_{\mathrm{G}}^2/8$, with $\mathcal{C}_{\mathrm{G}} \equiv -(4/3)r\,\partial_r\zeta$. For Gaussian curvature perturbations, $\mathcal{C}_{\mathrm{G}}$ is Gaussian with zero mean. At Hubble crossing, $aHr_m = 1$, its variance is
\begin{equation}
    \sigma_{\mathrm{G}}^2(r_m) = \frac{16}{81}\int_0^\infty\mathrm{d}\ln k\,(kr_m)^4 W^2(kr_m)T^2(kr_m)\mathcal{P}_\zeta(k),
\end{equation}
where $W(z) = 3(\sin z - z\cos z)/z^3$ is the real-space top-hat window and $T(z) = W(z/\sqrt{3})$ is the radiation transfer function evaluated at crossing. We use the same lognormal spectrum as in the Letter. Here $r_m$ is the comoving compaction scale varied in the formation integral. The horizon mass satisfies $M_H = M_{H,\star}(k_\star r_m)^2$, where $M_{H,\star}$ is the background horizon mass when the reference scale $k_\star^{-1}$ crosses the Hubble radius. For the chosen $f_\star$ and thermal history, $M_{H,\star} \simeq 3.71\times10^{-12}M_\odot$.

The formation mass fraction, including critical collapse, is
\begin{equation}
    \beta(M_H) = \int_{\mathcal{D}}\frac{\mathrm{d}\mathcal{C}_{\mathrm{G}}}{\sqrt{2\pi}\,\sigma_{\mathrm{G}}}\frac{M_{\mathrm{PBH}}}{M_H}\exp\!\left[-\frac{\mathcal{C}_{\mathrm{G}}^2}{2\sigma_{\mathrm{G}}^2}\right].
\end{equation}
Here $\mathcal{D}$ imposes $\mathcal{C} > \mathcal{C}_{\mathrm{th}}$ and $\mathcal{C}_{\mathrm{G}} < 4/3$, restricting the integral to type-I collapse. We adopt a representative narrow-spectrum threshold $\mathcal{C}_{\mathrm{th}} = 0.59$~\cite{Musco:2020jjb} and $M_{\mathrm{PBH}}/M_H = 3.3(\mathcal{C} - \mathcal{C}_{\mathrm{th}})^{0.36}$~\cite{Ferrante:2022mui}. Redshifting the PBH density as nonrelativistic matter under entropy conservation gives
\begin{equation}
    f_{\mathrm{PBH}} = \frac{\Omega_{r,0}}{\Omega_{\mathrm{DM},0}}\int\mathrm{d}\ln M_H\,\beta(M_H)\frac{g_{*,\rho,f}}{g_{*,\rho,0}}\frac{g_{*,s,0}}{g_{*,s,f}}\frac{T_f(M_H)}{T_0},
\end{equation}
where the subscript $f$ denotes formation and $T_f(M_H)$ is the formation temperature. We take $g_{*,\rho,f} = g_{*,s,f} = 106.75$, $T_0 = 2.7255\,\mathrm{K}$, and $h^2\Omega_{\mathrm{DM},0} = 0.12$. Using the radiation-era relation $M_H = 1/(2H_f) \propto T_f^{-2}$ then yields
\begin{equation}
    f_{\mathrm{PBH}} \simeq 3.76\times10^8\int\mathrm{d}\ln M_H\left(\frac{M_H}{M_\odot}\right)^{-1/2}\beta(M_H).
\end{equation}
The integral covers the relevant formation horizon masses and the critical-collapse mass weighting is already included in $\beta$.

At a fixed observed GW peak height and for a fixed primordial spectral shape and characteristic scale, the exact second-order amplitude scaling gives
\begin{equation}
    A_\zeta^{(2)} = A_\zeta\sqrt{R_{\mathrm{p}}(A_\zeta)}.
\end{equation}
We evaluate the same abundance function at $A_\zeta$ and $A_\zeta^{(2)}$. For $A_\zeta = 10^{-2}$, this gives $A_\zeta^{(2)} \simeq 7.37\times10^{-3}$. The corresponding abundances are $f_{\mathrm{PBH}}(A_\zeta) \simeq 1.09\times10^{-2}$ and $f_{\mathrm{PBH}}(A_\zeta^{(2)}) \simeq 9.94\times10^{-8}$, with a ratio of approximately $1.10\times10^5$.

\ifdefined\includedinmain
\else
    \clearpage
    \bibliography{ref}

    \end{document}
\fi

\end{document}